\documentclass[twocolumn,longtable]{aastex7}

\usepackage{booktabs} 
\usepackage{multirow} 
\usepackage{natbib}
\usepackage{amsmath,graphicx,hyperref}
\usepackage{txfonts}
\usepackage{booktabs}
\usepackage{graphicx}
\usepackage{threeparttable}
\usepackage{xcolor}

\shorttitle{Quaoar’s Shape and Gravity: Constraints on Differentiation and Nonhydrostatic Support}
\shortauthors{Kiss \& Farkas-Takács}

\graphicspath{{./}{figs/}}
\def\gcc{g\,cm$^{-3}$}

\begin{document}

\title{Quaoar’s Shape and Gravity: Constraints on Differentiation and Nonhydrostatic Support}

\correspondingauthor{Csaba Kiss}
\email{pkisscs@konkoly.hu}

\author[0000-0002-8722-6875]{Csaba Kiss}
\affiliation{Konkoly Observatory, HUN-REN Research Centre for Astronomy and Earth Sciences, MTA Centre of Excellence, Konkoly Thege 15-17, 1121 Budapest, Hungary}
%\affiliation{CSFK, MTA Centre of Excellence, Budapest, Hungary}
\affiliation{Institute of Physics and Astronomy, ELTE Eötvös Loránd University,
Budapest, Hungary}
\email{pkisscs@konkoly.hu}

%\footnote{$^*$corresponding author}

\author[0000-0001-5531-1381]{Anikó Farkas-Takács}
\affiliation{Konkoly Observatory, HUN-REN Research Centre for Astronomy and Earth Sciences, MTA Centre of Excellence, Konkoly Thege 15-17, 1121 Budapest, Hungary}
\email{farkas.aniko@csfk.org}

\begin{abstract}
Quaoar's occultation-derived shapes, rotational light curves,
and satellite-based gravitational constraints provide a joint
test of its internal differentiation and departure from
hydrostatic equilibrium. We combine early serpentinization
simulations with interior models ranging from locally mixed
compositions to segregated rock--serpentine--ice layers.
For the proposed oblate and triaxial figures, we calculate
gravitational quadrupoles, approximate hydrostatic references,
and whole-body stress diagnostics of the required mechanical
support. Mineral hydration depends strongly on formation time,
modifying both the silicate composition and the remaining
water inventory. For the 8.84~h rotation period corresponding
to a single-peaked light curve, differentiation improves
agreement with the low satellite orbit derived gravitational
quadrupole but produces an equilibrium figure rounder than
the nominal occultation solution. Prescribing the observed
oblate flattening gives whole-body equivalent stresses below
1~MPa, compared with several MPa or more for the proposed
triaxial configurations at the 17.68~h period corresponding
to a double-peaked light curve; some of these triaxial configurations
remain compatible with the satellite-based gravitational
constraints. The oblate figure rotating at
8.84~h requires the least integrated deviatoric support,
making it the least mechanically demanding candidate for
long-term preservation among the tested nonhydrostatic models.
Interpreting it as a differentiated oblate fossil figure
would require more despinning than Weywot's outward migration
can supply at its currently estimated mass. Quaoar's shape
and gravitational quadrupole therefore constrain its internal
and rotational evolution jointly, while preservation over
the age of the Solar System remains dependent on the thermal
structure and rheology of the supporting material.

\end{abstract}


\section{Introduction} \label{sect:intro}

The shapes and gravitational fields of large trans-Neptunian objects (TNOs) provide complementary constraints on their internal structure and evolution. Stellar occultations and rotational light curves constrain the exterior figure \citep{Sicardy2024}, whereas non-Keplerian satellite motion can constrain the gravitational quadrupole and hence the distribution of mass within the body \citep{Proudfoot2024}.  These observables need not imply the same degree of deformation: a centrally concentrated interior can produce a smaller gravitational quadrupole than a homogeneous body with the same external shape. Their joint interpretation therefore requires assumptions about differentiation, internal-interface geometry, and the extent to which the present figure has relaxed toward hydrostatic equilibrium.

Large size alone does not establish that a TNO has a fluid equilibrium figure. \citet{Holsapple2004,Holsapple2007} showed that frictional resistance permits a broader range of shapes and rotation rates than the classical fluid sequences, explicitly discussing Haumea as an example. Conversely, departure from a homogeneous Jacobi figure does not by itself establish a need for material strength, because differentiation changes the equilibrium configuration. \citet{Dunham2019} explored this possibility for Haumea by calculating rotating differentiated figures with a rocky core and an ice mantle. The nearly spherical shapes of Pluto and Charon provide a contrasting observational case: neither body exhibits a detectable rotational bulge at the precision of the New Horizons limb measurements \citep{Nimmo2017}. Together, these examples motivate treating interior structure, equilibrium, and preservation of inherited deformation as separate questions.

Quaoar offers a particularly useful test because its exterior figure and gravitational quadrupole are constrained independently, but their interpretation remains dependent on the adopted shape and rotation. Visible and thermal light curves favour a triaxial interpretation with an approximately 17.7-hour period \citep{Kiss2024,MargotiTriaxial2026}. % Those authors proposed that an initially faster rotation might have established a triaxial figure that subsequently became frozen in, with tidal interaction with Weywot slowing Quaoar to its present spin. 
In contrast, the multi-epoch occultation analysis of \citet{Margoti2026} obtained an oblate solution with $f=(a-c)/a=0.097\pm0.011$, compatible within uncertainties with a homogeneous Maclaurin interpretation, and implying a single-peaked light curve with 8.84~h rotation period. A subsequent triaxial reconstruction yields a larger volume and lower bulk density \citep{MargotiTriaxial2026}, requiring the interior models to be reconsidered at the corresponding mass and volume. 
%rather than just changing the external axis ratios alone.

Whether differentiation can reconcile the proposed triaxial shape with hydrostatic equilibrium has already been investigated directly. \citet{StaelenHure2026} developed a self-consistent-field method for multilayer rotating bodies and applied their two-layer equilibrium sequences to the shape proposed by \citet{Kiss2024}. Within their explored configurations, differentiation shifts the axisymmetric--triaxial bifurcation insufficiently to accommodate that shape. Their result makes nonhydrostatic support a central issue, but does not determine its magnitude for compositionally constrained Quaoar interiors. Independently, \citet{Proudfoot2025Weywot} compared shape-based gravitational harmonics with Weywot's non-Keplerian orbit and found that their low, pole-constrained $J_2$ favours differentiation; their alternative robust-outlier fits provide upper limits on $J_2$. These orbital solutions constrain possible mass distributions, but do not establish the mechanical admissibility or longevity of a prescribed figure.

%Related problems have been investigated elsewhere in the Solar System. Nonhydrostatic core geometries have been invoked to interpret Enceladus's shape and gravity \citep{McKinnon2013}, while joint gravity--shape models of Enceladus and Dione demonstrate the importance of compensation within layered interiors \citep{Beuthe2016}. For Iapetus, despinning-stress calculations explicitly connect preservation of a fossil rotational bulge to lithospheric support \citep{SingerMcKinnon2011}. These precedents distinguish three necessary parts of a fossil-figure interpretation: identifying a possible earlier configuration, providing an evolution pathway to the present spin, and demonstrating sufficiently slow mechanical relaxation. A static stress estimate addresses only part of this problem.

%Mineral hydration provides a physical connection between early thermal evolution and the interiors relevant to these figure calculations. 

{During the early evolution of icy bodies, liquid water can
react with anhydrous silicate minerals and alter the
composition of their rocky material. One such process is
serpentinization, in which olivine and pyroxene react with
water to form hydrated minerals of the serpentine group.
The reaction releases heat and incorporates part of the
initially free water into minerals; its extent depends on
formation time, size, and the initial rock-to-water ratio
\citep{Farkas2022,Farkas2023}. Serpentinization therefore
modifies both the silicate component and the free-water
inventory available to form an ice mantle or, under
suitable thermal conditions, a subsurface ocean.
Subsequent differentiation can redistribute these
components into distinct layers, producing different
radial density profiles while conserving their total masses.

These chemical and structural changes have consequences
beyond the initial formation phase. The internal mass
distribution and material properties influence the body's
response to rotation, tidal interactions, and collisions,
as well as its ability to preserve an earlier shape.
Measurements of shape and gravity can therefore help
constrain the consequences of hydration and differentiation,
providing observable tests of processes occurring in
otherwise inaccessible interiors.}

In this work, we use serpentinization-derived component inventories to investigate Quaoar's figure, gravitational quadrupole, and required nonhydrostatic support. We compare homogeneous and locally mixed configurations with mixed silicate cores and fully segregated rock--serpentine--ice interiors, evaluating alternative oblate and triaxial shape prescriptions at their adopted size and density. We compute gravitational harmonics directly from the mass distribution and use a common tensor-virial stress diagnostic to compare prescribed configurations. The aim is to determine which combinations of composition, differentiation, and interface geometry are compatible with the observational constraints, and to distinguish this compatibility from hydrostatic equilibrium or long-term mechanical survival. This approach connects early mineral hydration and internal differentiation to present-day shape and gravity, providing constraints on how rotational evolution, collisions, and subsequent thermal and mechanical relaxation may have shaped Quaoar.

%%%%%%%%%%%%%%%%%%%%%%%%%%%%%%%%%%%%%%%%%%%
\section{Constraints from occultation and satellite orbit measurements \label{sect:quaoar_observational_constraints}}

%\subsection{Observational constraints on Quaoar's size, shape, and rotation}

Quaoar's size and three-dimensional figure have been investigated
through stellar occultations, visible and thermal light curves, and
the orbital motion of its satellite Weywot. These observations provide
complementary constraints, but their interpretation remains dependent
on the adopted shape, spin orientation, and contribution of surface
albedo variations to the rotational modulation. We distinguish the
published shape solutions from the parameters adopted for our
interior calculations. Throughout, $a\geq b\geq c$ denote semiaxes,
and $R_{\rm eq}=(abc)^{1/3}$ is the volume-equivalent radius.

%%%%%%%%%%%%%%%%%%%%%%%%%%%%%%%%%%%%%%%%%%%%%%%%%%%%%%%
\begin{table*}[htbp]
\centering
\small
\begin{tabular}{p{3.8cm}cccccc}
\hline
Reference/model &
$a$ & $b$ & $c$ & $R_{\rm eq}$ & $\rho$ & $P$ \\
& (km) & (km) & (km) & (km) &
(g\,cm$^{-3}$) & (h) \\
\hline
\citet{Margoti2026}, oblate
& $566.1^{+2.5}_{-2.2}$
& $a$
& $511.2^{+3.6}_{-3.7}$
& $547.2\pm2.3$
& $1.760\pm0.109$
& $8.8394\pm0.0002$ \\
\citet{MargotiTriaxial2026}, triaxial
& $620.7^{+3.3}_{-2.8}$
& $546.5^{+6.0}_{-5.6}$
& $511.5^{+5.3}_{-5.5}$
& $557.85\pm4.70$
& $1.663\pm0.127$
& $17.6792^{+0.0214}_{-0.0186}$ \\
\citet{Kiss2024}, triaxial
& $643.1^{\mathrm{a}}$
& $540.4^{\mathrm{a}}$
& $465.8^{\mathrm{a}}$
& $545\pm20$
& $1.77$
& $17.752\pm0.144$ \\
\citet{Proudfoot2025Weywot} / ~~~\citet{Margoti2024}
& $583.3\pm2.6$
& $555.3\pm1.0$
& $510.0\pm1.0$
& $548.8\pm1.1$
& $1.751\pm0.013^{\mathrm{b}}$
& $17.752^{\mathrm{c}}$ \\
\hline
\end{tabular}
\caption{Published and adopted shape parameters of Quaoar.
The quantities $a$, $b$, and $c$ are semiaxes, and
$R_{\rm eq}=(abc)^{1/3}$ is the volume-equivalent radius.
These values describe the source models, rather than the common
normalizations adopted in some of our calculations.
%\textit{References.}
%\citet{Margoti2026};
%\citet{MargotiTriaxial2026}, supplied triaxial manuscript;
%\citet{Kiss2024};
%\citet{Proudfoot2025Weywot}, Section~V.1 and Table~2.
$^{\mathrm{a}}$Calculated from the nominal
$D_{\rm eq}=1090$~km and published ratios
$a/b=1.19$ and $b/c=1.16$.
The diameter uncertainty does not provide independent uncertainties
on the axis ratios.
%$^{\mathrm{b}}$Reported density range, not a symmetric confidence interval.
$^{\mathrm{b}}$Density obtained by combining the orbital mass with
the adopted occultation shape; the quoted uncertainty is statistical.
Proudfoot et al.\ attribute this mildly triaxial shape to an earlier
Margoti model. It is distinct from the later oblate solution and is
not an independent shape measurement by Proudfoot et al.
$^{\mathrm{c}}$Spin period adopted from \citet{Kiss2024}.
The separate nominal $c=545$~km used in the orbital calculation is
not the polar axis of the adopted occultation shape.
All gravitational coefficients in that analysis use
$R_{\rm ref}=549$~km.
For the Margoti triaxial solution, $R_{\rm eq}$ is half the reported
volume-equivalent diameter. Direct multiplication of the rounded
nominal semiaxes gives $R_{\rm eq}=557.75$~km.
}
\label{table:quaoar_shape_models}
%\begin{minipage}{0.98\textwidth}
%\footnotesize
%\end{minipage}
\end{table*}
%%%%%%%%%%%%%%%%%%%%%%%%%%%%%%%%%%%%%%%%%%%%%%%

The multi-epoch occultation analysis of \citet{Margoti2026} obtained
an oblate solution with
$a=b=566.1^{+2.5}_{-2.2}$~km and
$c=511.2^{+3.6}_{-3.7}$~km. The corresponding volume-equivalent
diameter is $1094.4\pm4.6$~km, and the intrinsic flattening is
$f=(a-c)/a=0.097\pm0.011$. Combining the inferred volume with the
system mass gives a bulk density of $1.760\pm0.109$~g\,cm$^{-3}$.
For the adopted short rotation period,
$P=8.8394\pm0.0002$~h, the density inferred under the homogeneous
Maclaurin-equilibrium assumption is
$1.859\pm0.200$~g\,cm$^{-3}$, consistent with the mass-based
density within the quoted uncertainties. This agreement is conditional
on the homogeneous equilibrium interpretation and does not establish
equilibrium for a differentiated interior.

A subsequent joint analysis of occultations and rotational photometry
favours a triaxial solution with
$a=620.7^{+3.3}_{-2.8}$~km,
$b=546.5^{+6.0}_{-5.6}$~km, and
$c=511.5^{+5.3}_{-5.5}$~km
\citep{MargotiTriaxial2026}.
The reported volume-equivalent diameter is $1115.7\pm9.4$~km,
the bulk density is $1.663\pm0.127$~g\,cm$^{-3}$, and the rotation
period is $17.6792^{+0.0214}_{-0.0186}$~h.
Relative to the oblate solution, the polar extent is essentially
unchanged, while the two equatorial axes separate into a longer and
a shorter axis. The nominal volume is approximately 6\% larger.
The triaxial model explains the rotational modulation without
requiring albedo variations, although the authors retain a spotted
oblate configuration as a viable alternative. The quoted uncertainties
are conditional on the respective model assumptions; they do not
quantify the uncertainty associated with choosing between these
shape hypotheses. We therefore retain both shape hypotheses when assessing Quaoar's internal structure and nonhydrostatic support. The differences between these models are also reflected in the chemical evolution calculations (Sect.~\ref{sect:serp}), where we use two models with different equivalent radius and bulk density as input parameters (see Table~\ref{table:serp}). 

An earlier thermophysical analysis by \citet{Kiss2024} also favoured
a triaxial interpretation, with $a/b=1.19$, $b/c=1.16$, and a
volume-equivalent diameter of approximately $1090\pm40$~km.
These nominal values imply semiaxes
$(a,b,c)\simeq(643.1,540.4,465.8)$~km, and a corresponding density of 1.77~g\,cm$^{-3}$;
the double-peaked light-curve solution has a period of
$17.752\pm0.144$~h. The relatively large radiometric size uncertainty
reflects, in part, uncertain satellite and ring contributions to the
thermal flux. 

The orbital analysis of \citet{Proudfoot2025Weywot} provides an independent mass constraint, rather than an independent determination of Quaoar's semiaxes. Their pole-constrained solution gives $M_{\rm Q}=(1.21227\pm0.00539)\times10^{21}$~kg.
For interpreting the gravitational quadrupole, they adopt an earlier occultation shape attributed to \citet{Margoti2024}, with $(a,b,c)=(583.3\pm2.6,555.3\pm1.0,510.0\pm1.0)$~km and
$R_{\rm eq}=548.8\pm1.1$~km. This mildly triaxial configuration differs from the later Margoti oblate solution. Combining their orbital mass with the adopted occultation volume yields $\rho=1.751\pm0.013$~g\,cm$^{-3}$, with the quoted statistical uncertainty not encompassing all shape systematics.
Their orbital calculation adopts $P=17.752$~h, while gravitational
coefficients are normalized to $R_{\rm ref}=549$~km; neither quantity
constitutes a new size or rotation measurement.

%The triaxial solution of \citet{MargotiTriaxial2026} provides a viable alternative to the oblate interpretation, reproducing both the occultation data and rotational photometry without requiring surface albedo variations. The authors report smaller occultation residuals than for the earlier oblate solution. However, this improvement alone does not establish a unique shape interpretation, because the competing models differ in their geometric and photometric assumptions. An oblate body with longitudinal albedo variations remains a viable alternative, as also acknowledged in their Appendix~A, although the tested spot model is poorly constrained. We therefore retain both shape hypotheses when assessing Quaoar's internal structure and nonhydrostatic support. The differences between these models are also reflected in the chemical evolution calculations (Sect.~\ref{sect:serp}), where we use two models with different equivalent radius and bulk density as input parameters (see Table~\ref{table:serp}). 

The non-Keplerian orbital solution also constrains Quaoar's
gravitational quadrupole. Assuming that the spin pole is aligned
with the ring pole, \citet{Proudfoot2025Weywot} obtain
\( 
 J_2=0.018^{+0.009}_{-0.008}, ~R_{\rm ref}=549~\mathrm{km},
\)
where the quoted limits represent the 16th and 84th percentiles.
Their alternative fits incorporating robust outlier detection yield upper limits of $J_2<0.026$ and $J_2<0.042$ at the reported $1\sigma$ and $2\sigma$ levels, respectively. These upper limits are one-sided constraints from alternative fits, rather than symmetric uncertainties on the pole-constrained estimate. The result depends substantially on the pole assumption: the unconstrained-pole fit gives $J_2=0.379^{+0.160}_{-0.191}$, illustrating the degeneracy between the quadrupole, orbital orientation, and treatment of astrometric centre-of-light offsets. Accordingly, we compare our interior models with both the pole-constrained interval and the robust-fit
upper limits, without treating them as independent measurements. All model coefficients are expressed at the same reference radius, since the dimensional quadrupole constrained by the orbit is
$J_2R_{\rm ref}^{2}$.

%%%%%%%%%%%%%%%%%%%%%%%%%%%%%%%%%%%%%%%%%%%
\section{Early chemical evolution results \label{sect:serp}}

\begin{table*}
\centering
\setlength{\tabcolsep}{3pt}
\begin{tabular}{lrrrrrrrrrrr}
\hline
Model & $t_0$ & $\rho_{\rm ref}$ & $D_{\rm ref}$
& Rock:water & Rock:serp.:water
& $M_{\rm ice}$ & $R_{\rm rock}$ & $d_{\rm serp}$ & $d_{\rm ice}$
& $\phi_{\rm ice}$ & $\epsilon_V$ \\
& (Myr) & (kg\,m$^{-3}$) & (km)
& (\%) & (\%) & ($10^{20}$\,kg)
& (km) & (km) & (km) & (\%) & (\%) \\
\hline
%\rowcolor{black!5}
\hline
%\rowcolor{black!5}
Quaoar-1 & 3 & 1750 & 1094 & 71:29 & 45.2:29.2:25.5
& 3.068 & 339 & 79 & 129 & 14 & 81 \\
%\rowcolor{black!12}
& 4 & 1750 & 1094 & 71:29 & 62.9:9.0:28.2
& 3.385 & 380 & 23 & 145 & 12 & 25 \\
%\rowcolor{black!20}
& 5 & 1750 & 1094 & 71:29 & 70.7:$<$0.1:29.3
& 3.525 & 395 & 0 & 152 & 12 & $<$0.1 \\
\hline
Quaoar-2 & 3 & 1663 & 1116 & 67:33 & 49.0:20.3:30.7
& 3.711 & 349 & 55 & 153 & 12 & 66 \\
 & 4 & 1663 & 1116 & 67:33 & 62.7:4.6:32.8
& 3.957 & 380 & 12 & 166 & 11 & 15 \\
 & 5 & 1663 & 1116 & 67:33 & 66.6:$<$0.1:33.4
& 4.029 & 388 & 0 & 170 & 11 & $<$0.1 \\
\hline
\end{tabular}
\caption{Compositions and reconstructed internal structures for the Quaoar serpentinization simulations. 
The columns are: model ID; 
the start time of the simulation after CAI formation; input bulk density; input effective diameter; starting rock/water fraction; Rock/serpentine/water fraction at the end of the simulation; Mass of water(ice) component at the end of the simulation; Radius of the rocky core, thickness of the serpentine layer and that of the ice mantle, 
assuming perfect segregation; adopted mantle porosity; bulk efficiency of the serpentinization process.
\label{table:serp}}
\end{table*}

To investigate how serpentinization may have affected Quaoar's early internal structure, beyond the segregation and differentiation of its rock and ice components, we applied the model by \citet{Farkas2022} and \citet{Farkas2023}. The model follows the thermal, chemical, and compositional evolution of the water and rocky components during accretion, including radiogenic heating, accretional heating, and heat released by serpentinization. We considered accretion beginning at $3$, $4$, and $5\,\mathrm{Myr}$ after CAI formation and continuing for $1\,\mathrm{Myr}$, with the accreted material assumed to have a constant ice-to-rock ratio. The simulations were followed for an additional $0.5\,\mathrm{Myr}$ after accretion ended, giving a total modeled interval of $1.5\,\mathrm{Myr}$ from the onset of accretion. 
{The additional 0.5~Myr after accretion allows the rapid hydration episodes to develop: once effectively initiated, serpentinization can proceed on timescales of several tens of thousands of years, although colder layers may remain only partially altered \citep{Farkas2023}.
By this stage, accretion has ceased and much of the rapid
hydration is expected to have occurred in layers where the
reaction was efficiently initiated. The endpoint temperatures therefore are typically close to the early thermal maxima in these layers, although continued radiogenic heating and heat redistribution can produce subsequent temperature changes. The simulations do not follow the long-term cooling of the body.  }

The model is one-dimensional and assumes spherical symmetry, with all calculations performed in concentric spherical shells. The resulting radial profiles are therefore expressed as functions of the volume-equivalent radius. The principal outputs used here are the final mass fractions of residual rock, serpentine, and water. We assume that the corresponding bulk mass fractions remain unchanged during subsequent evolution and use them to construct alternative present-day internal configurations (Sect.~\ref{sect:shape}).

The serpentinization model includes pressure-dependent porosity; consequently, its final component
inventories need not reproduce the adopted bulk volume when reassembled using compact constituent densities alone. In the post-simulation structure models, we treat rock and
serpentine as compact and assign the required volume excess to the ice mantle, providing an apoted mantle porosity of $\phi_{\rm ice}=1-\rho_{\rm ice,eff}/\rho_{\rm ice,0}$, where $\rho_{\rm ice,0}=933.08$~kg\,m$^{-3}$. 
{The adopted effective water ice melting temperature of 268~K follows the saturated MgSO$_4$ solution approximation used by \citet{Farkas2022}. During melting, additional heat, including that released by serpentinization, is absorbed as latent heat, keeping the temperature approximately constant while ice is converted into liquid water, leading to a 'melting plateau' in that period. }
%This prescription accounts for the volume budget associated with the adopted composition and the original treatment of porosity, but redistributes the required pore volume into the mantle rather than retaining the simulated radial porosity profile. The resulting effective porosity is held fixed between interface-shape prescriptions and does not imply long-term survival of the pore space.

We considered two models for Quaoar, representing the two main size--density groups among the solutions reported in the literature (Table~\ref{table:quaoar_shape_models}). Quaoar-1 adopts $\rho$=1.75\,\gcc\ and D$_{\rm eff}$\,=\,1094\,km, representative of the solutions discussed by \citet{Margoti2026,Kiss2024,ProudfootWeywot2025}, whereas Quaoar-2 adopts $\rho$=1.66\,\gcc\ and D$_{\rm eff}$\,=\,1116\,km, corresponding to the triaxial solution of \citet{MargotiTriaxial2026}. Here, D$_{\rm eff}$ denotes the volume-equivalent diameter. The simulation parameters and results are summarised in Table~\ref{table:serp}.

%The amount of hydrated minerals formed depends strongly on the formation onset time. % At t$_0$\,=\,3\,Myr, the serpentinization efficiency is $\sim$80\%, while it is nearly zero at t$_0$\,=\,5\,Myr -- this latter configuration correspond to an unmodified rock-water ratio. 

\begin{figure}
    \centering
    \includegraphics[width=0.99\linewidth]{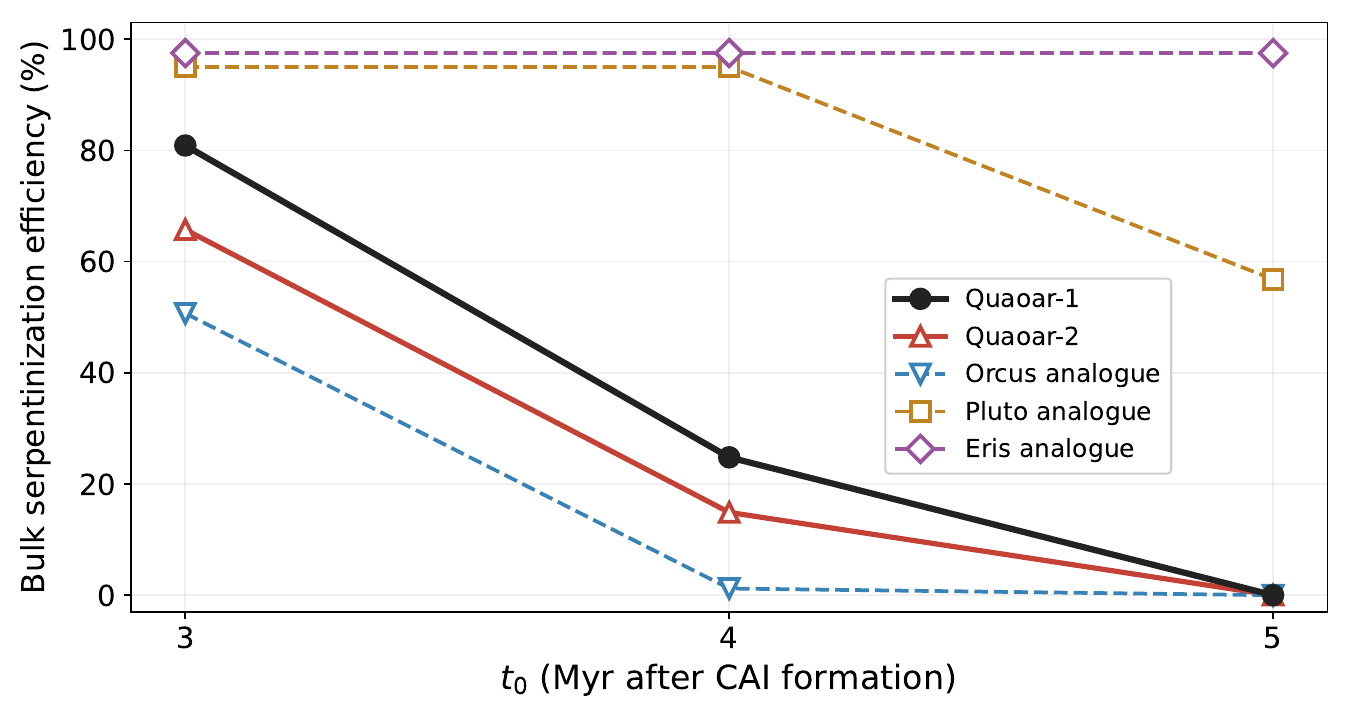}
\caption{Bulk serpentinization efficiency as a function of accretion start time
$t_0$ after CAI formation for Quaoar-1,
Quaoar-2, and the Orcus
($R=400$\,km, $\rho$=1.53\,\gcc), Pluto
($R=1200$\,km, $\rho$=1.80\,\gcc), and Eris
($R=1200$\,km, $\rho$=2.40\,\gcc) analogue configurations
of \citet{Farkas2023}.  All values refer to the simulation endpoints, 1.5\,Myr after accretion begins. Lines connect the calculated cases to guide the eye.
}
    \label{fig:serp_efficiency}
\end{figure}

The bulk serpentinization efficiency ($\epsilon_V$, see Table~\ref{table:serp}) is the ratio of the total serpentine mass produced to the total maximum producible serpentine mass summed over all simulation shells. For Quaoar, this decreases sharply with increasing formation start time, from approximately 81\% in the Quaoar-1 case at $t_0=3$\,Myr to 25\% at 4\,Myr and nearly zero at 5\,Myr -- this latter configuration practically corresponds to an unmodified rock-water ratio. Quaoar's behaviour is intermediate between the smaller, less dense Orcus analogue and the larger Pluto analogue, as shown in Fig.~\ref{fig:serp_efficiency}.
%\citep[see also][]{Farkas2023}. 
The Eris analogue retains a high efficiency throughout the investigated interval, illustrating how a larger size and higher initial rock content can sustain efficient hydration even for later formation. %Here, efficiency denotes the shell-volume-weighted mean of the local conversion fractions, consistently with Table~\ref{table:serp}.
The lower density Quaoar-2 involves more water and less rock, leading to lower temperature (see below) and lowering the overall serpentinization efficiency.

%%%%%%%%%%%%%%%%%%%%%%%%%%%%%%%%%%%%%%%%%%%%%%%%%%%%%%%%
%%%%%%%%%%%%%%%%%%%%%%%%%%%%%%%%%%%%%%%%%%%%%%%%%%%%%%%%

\begin{figure}
    \centering
    \includegraphics[width=0.99\linewidth]{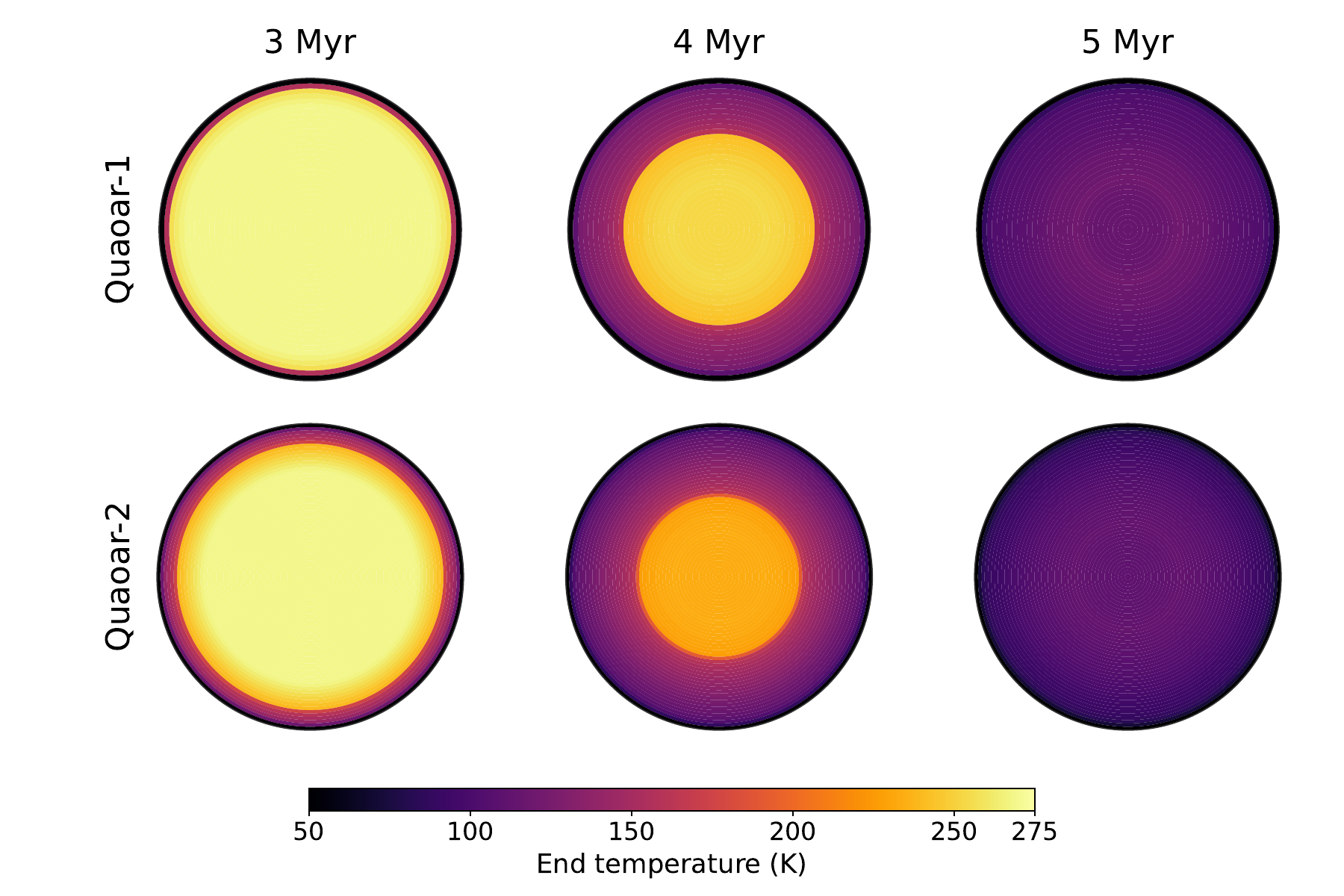}
   \caption{Temperature cross-sections of the Quaoar-1 and Quaoar-2 simulations for accretion beginning 3, 4, and 5\,Myr after CAI formation, as labelled. Colours show the temperature at the end of each simulation, 1.5\,Myr after the onset of accretion, using a common scale. Concentric annuli represent the original spherical simulation shells, before any assumed redistribution by differentiation. }
    \label{fig:temperature}
\end{figure}

The final temperature profiles show a pronounced dependence on the onset of accretion (Fig.~\ref{fig:temperature}). 
The 3\,Myr model develops an extended interior near the adopted melting plateau of approximately 268\,K in both cases, whereas the maximum final temperatures in the 4 and 5\,Myr models are approximately 254 and 120\,K, and 234 and 114\,K in the Quaoar-1 and 2 cases, respectively. These differences indicate that the conditions favourable for melting, differentiation, and mechanical relaxation depend strongly on formation time. The temperature plateau does not uniquely determine the liquid fraction, and the final profiles alone do not establish the extent of differentiation or the subsequent survival of a nonhydrostatic figure.

Table~\ref{table:serp} lists the final mass fractions of non-hydrated rock, hydrated rock, and free water ($m_{\rm nh}$, $m_{\rm h}$, and $m_{\rm w}$, respectively). For illustration, we also give the rocky core radius and the thicknesses of the hydrated mineral layer and ice mantle, assuming complete subsequent segregation of these components.

%%%%%%%%%%%%%%%%%%%%%%%%%%%%%%%%%%%%%%%%%%%
\section{Shape, gravitational harmonics and mechanical support \label{sect:shape}}

\subsection{Compatibility of shapes and gravitational harmonics \label{sect:j2vsf}}

\begin{figure*}[ht!]
    \centering
    \includegraphics[width=0.99\linewidth]{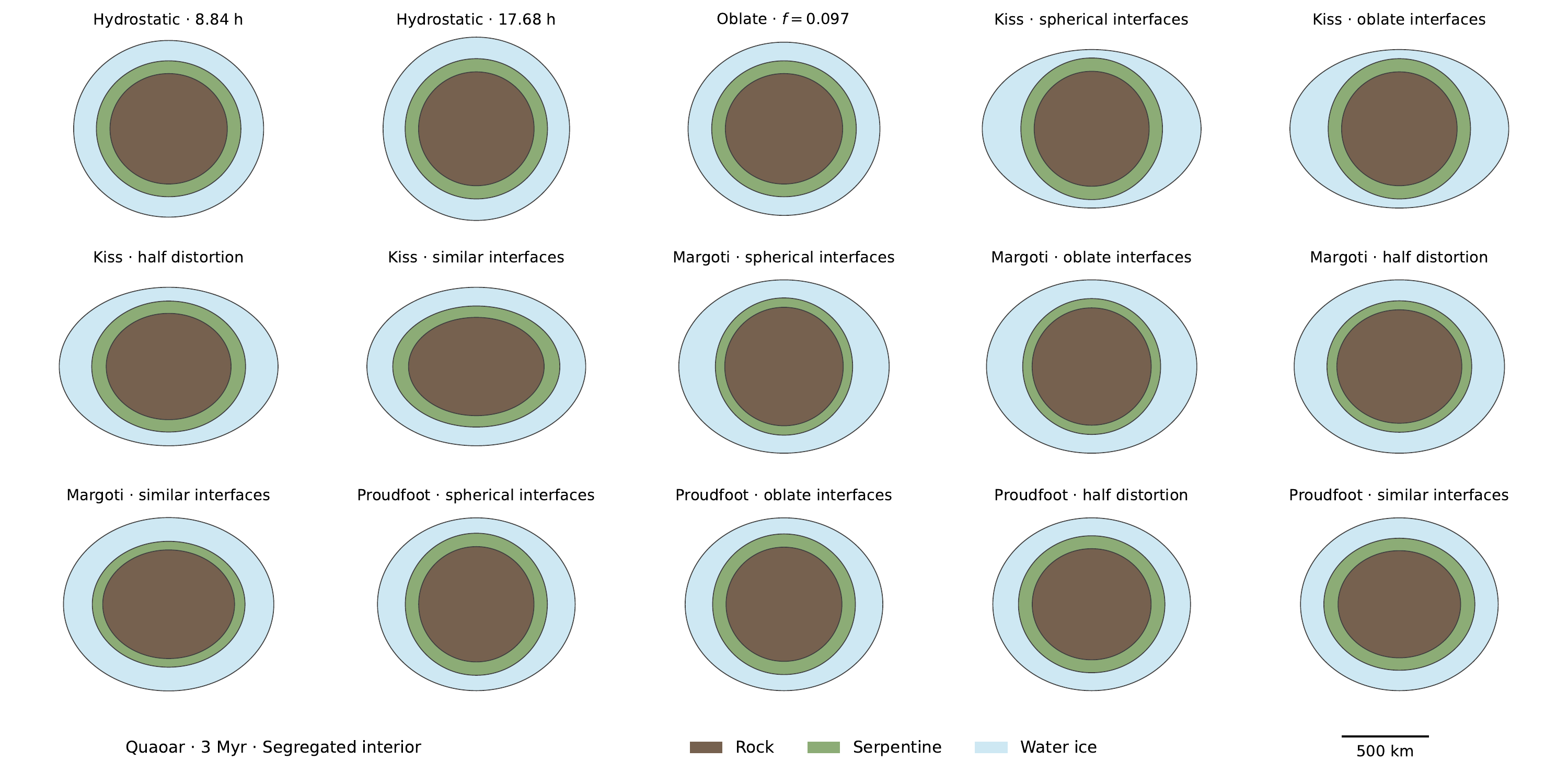}
    \caption{
Polar cross-sections of segregated Quaoar models derived from simulations starting 3~Myr after CAI formation. Brown, green, and blue indicate residual rock, serpentine, and water ice, respectively. The hydrostatic, prescribed oblate, Kiss, and Proudfoot models use the Quaoar-1 composition, whereas the Margoti triaxial
models use the Quaoar-2 composition.
Panels show approximate hydrostatic figures at rotation periods of 8.84 and 17.68~h, a prescribed oblate figure with $f=0.097$,
and three families of prescribed triaxial figures.
The Kiss models adopt $a/b=1.19$ and $b/c=1.16$ \citep{Kiss2024}; the Margoti models adopt $(a,b,c)=(620.7,546.5,511.5)$~km \citep{MargotiTriaxial2026}; and the Proudfoot models use the occultation-based shape adopted by
\citet{ProudfootWeywot2025}, with
$(a,b,c)=(583.3,555.3,510.0)$~km.
%The latter is an adopted shape, not an independent shape measurement from the satellite orbit. All sections lie in the $a$--$c$ plane.
The prescribed oblate model retains the internal boundaries of the 8.84~h hydrostatic reference.
For each triaxial family, internal interfaces are spherical, follow the corresponding long-period hydrostatic reference, have half the logarithmic axis distortion of the exterior, or are geometrically similar to the exterior. Component masses and volumes are conserved between interface prescriptions within each family. All panels share the same spatial scale, without exaggeration of flattening. Prescribed figures are illustrative nonhydrostatic configurations,
not demonstrated mechanically stable solutions.
}
    \label{fig:quaoar_figures}
\end{figure*}

We used the final component inventories from the serpentinization simulations to investigate how subsequent differentiation may affect Quaoar's figure and gravitational quadrupole. We compare a homogeneous benchmark, the original locally mixed radial composition profiles, a mixed rock--serpentine core beneath an ice mantle, and fully segregated rock--serpentine--ice layers. The original profiles are not necessarily radially uniform. Differentiation is imposed as a redistribution of the simulated material inventories rather than evolved dynamically. The oblate models and the triaxial geometries
based on \citet{Kiss2024} and adopted by
\citet{ProudfootWeywot2025} use the Quaoar-1 composition, whereas the larger, lower-density triaxial solution of
\citet{MargotiTriaxial2026} uses the Quaoar-2 composition. Component masses, densities, and volumes are held fixed between interface-shape prescriptions within each model family. Fig.~\ref{fig:quaoar_figures} illustrates the fully segregated configurations for simulations starting 3~Myr after CAI formation, which produce the largest hydrated-rock fractions.

\paragraph{Oblate configurations} 
To construct intermediate states between the original mixed profiles and complete segregation for the oblate cases, we interpolate the local component mass fractions as %at fixed enclosed mass coordinate $q=m/M$:
\begin{equation}
 X_j(q;z)=(1-z)X_j^{\rm orig}(q)
             +z X_j^{\rm seg}(q),
 \qquad 0\leq z\leq1,
 \label{eq:x1}
\end{equation}

{Here, $m$ is the enclosed mass, $M$ is the total body mass,
and $q=m/M$ is the normalized enclosed-mass coordinate;
$j$ denotes residual rock, serpentine, or water ice.
The dimensionless segregation parameter $z$ interpolates
between the original simulation profile ($z=0$) and the
fully segregated configuration ($z=1$). Thus, for example,
$z=0.5$ gives the arithmetic mean of the two endpoint
compositions at each enclosed-mass coordinate, rather than
implying that half of the material has physically segregated.
Both endpoints have the same integrated component
inventories, which are conserved throughout the interpolation.}

where $j$ denotes residual rock, serpentine, or water ice. The endpoints represent the original simulation profile ($z=0$) and the fully segregated configuration ($z=1$).
Both endpoints have the same integrated component inventories, which are therefore conserved throughout the interpolation. Assuming additive component volumes, the local mixture density and volume-equivalent radius follow from
\begin{equation}
 \rho(q;z)^{-1}=\sum_j\frac{X_j(q;z)}{\rho_j},
 ~
 r^3(q;z)=\frac{3M}{4\pi}
             \int_0^q\frac{dq'}{\rho(q';z)}.
             \label{eq:x2}
\end{equation}
The constituent densities $\rho_j$, including the adopted effective ice density, remain fixed. These intermediate profiles provide a prescribed sequence of increasing segregation, not a time-dependent differentiation calculation. The homogeneous benchmark and the mixed-silicate-core models are evaluated separately.

For rotation periods of 8.84 and 17.68~h, we construct approximate hydrostatic references by summing the gravitational potentials of nested homogeneous spheroids and imposing equal effective
potential at the equator and pole of each interface.
%\begin{equation}
% \Phi(a_i,0)-\frac{1}%{2}\omega^2a_i^2=\Phi(0,c_i),
% \qquad a_i^2c_i=r_i^3,
% \qquad \omega=\frac{2\pi}{P}.
%\end{equation}
%Here the enclosed volume of each interface is fixed, and the potential includes contributions from all layers. 
Restricting the interfaces to spheroids introduces an approximation for layered bodies \citep[e.g.][]{Hure2022}. 
%: the construction reproduces the homogeneous Maclaurin solution but does not enforce an exact equipotential at every latitude. 

{An exact hydrostatic surface has constant effective potential $U=\Phi-\omega^2\zeta^2/2$, where $\Phi$ is the gravitational potential, $\omega$ is the angular speed and $\zeta$ is the distance from the rotation axis. Our construction enforces this condition at the equator and pole, but small departures can remain at intermediate latitudes. We quantify these departures by the sampled peak-to-peak variation $\Delta U$ 
%$\Delta U=\max(U)-\min(U)$ 
along the surface. For the differentiated Quaoar-1 reference models, the maximum normalized residual is $\Delta U/(GM/R)\simeq3.3\times10^{-4}$ at 8.84~h and
$1.9\times10^{-5}$ at 17.68~h. A conversion to surface-displacement scales suggests absolute corrections of order $10^{-4}$--$10^{-5}$ in $f$ and smaller corrections in $J_2$, provided that the internal interfaces have comparable fractional deviations.}

%For the differentiated Quaoar-1 reference models, the maximum sampled peak-to-peak normalized effective-potential residual is $\Delta U/(GM/R)\simeq3.3\times10^{-4}$ at 8.84~h and $1.9\times10^{-5}$ at 17.68~h.

We calculate the gravitational quadrupole directly from the principal moments of inertia,
\begin{equation}
 J_2=\frac{C-(A+B)/2}{MR_{\rm ref}^{2}},
 \qquad R_{\rm ref}=549~\mathrm{km},
\end{equation}
where $C$ is the moment about the spin axis and $A$ and $B$ are the moments about the equatorial principal axes. The moments are obtained by integrating over the nested ellipsoidal layers using their adopted densities and semiaxes. The common reference radius matches that used in the satellite-orbit analysis and need not equal the physical radius of each shape model.
%The occultation analysis of \citet{Margoti2026} gives an oblate figure with $a=b=566.1^{+2.5}_{-2.2}$~km, $c=511.2^{+3.6}_{-3.7}$~km, and intrinsic flattening $f=(a-c)/a=0.097\pm0.011$. The ring-pole-constrained orbit solution of \citet{ProudfootWeywot2025} yields $J_2=0.018^{+0.009}_{-0.008}$, with uncertainties corresponding to the 16th and 84th percentiles. Their alternative robust-outlier fits give upper limits of $J_2<0.026$ and $<0.042$ at the quoted $1\sigma$ and $2\sigma$ levels. These are alternative orbit-fit constraints, not independent measurements to combine. The pole-constrained inference additionally assumes alignment of the spin and ring poles. The overlap of the separately plotted shape and quadrupole intervals is therefore not a joint confidence region. 

\begin{figure*}
    \centering
    \includegraphics[width=0.99\linewidth]{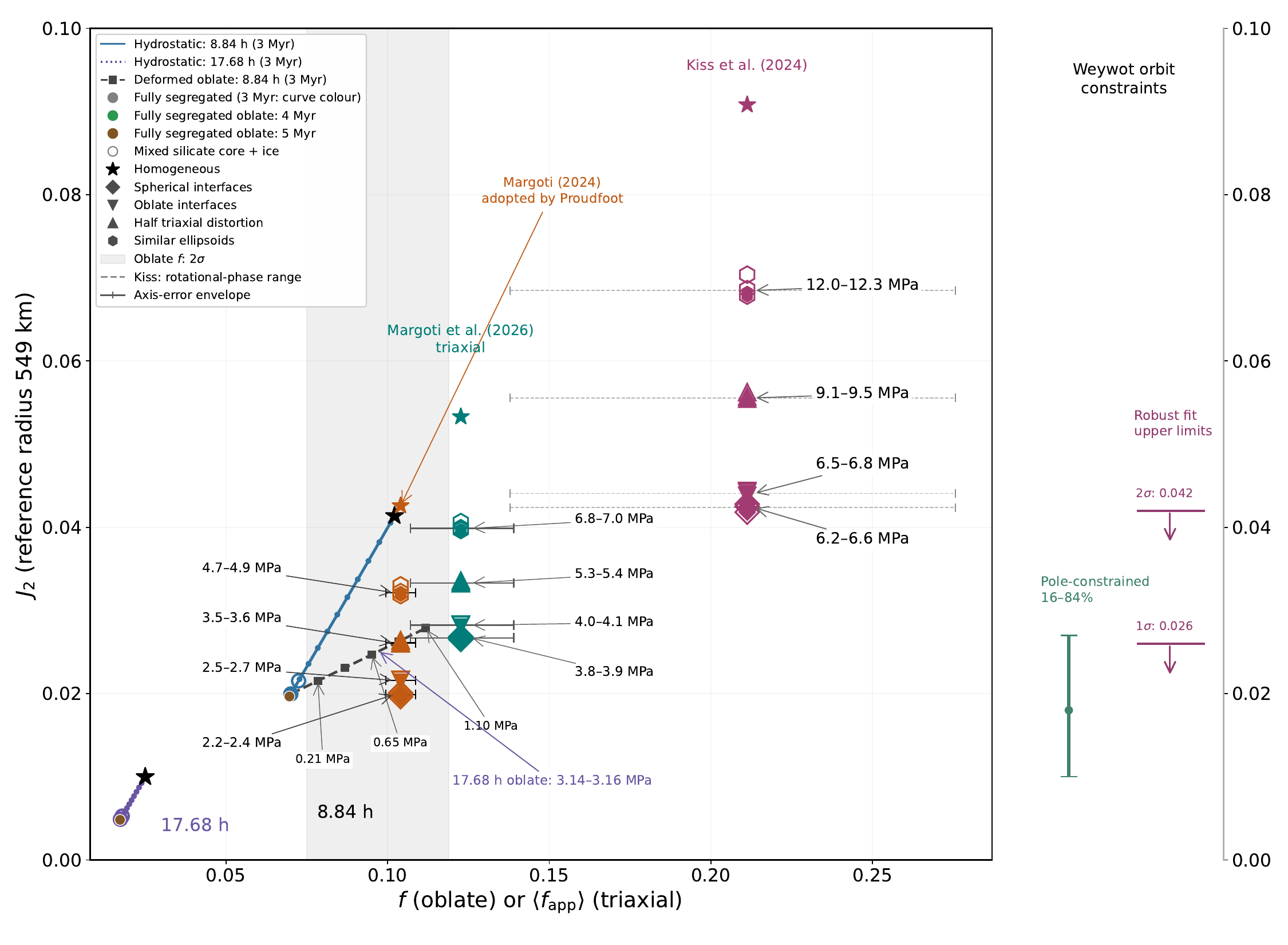}
    %{shape_J2_with_new_margoti.pdf} 
    \caption{Gravitational quadrupole coefficient $J_2$, normalized to a reference radius of 549~km, versus flattening for the Quaoar interior models. Colours distinguish model families and the additional 4- and 5-Myr fully segregated oblate endpoints, as indicated in the legend. Filled and open symbols denote fully segregated rock--serpentine--ice interiors and mixed rock--serpentine cores beneath ice mantles, respectively. Solid and dotted curves show approximate hydrostatic sequences at 8.84 and 17.68~h, while dashed tracks show prescribed oblate deformations at 8.84~h using the 3-Myr models. Stars mark homogeneous benchmarks. Triaxial models adopt the external axis ratios of the indicated models; their horizontal coordinate is the rotational-phase-averaged apparent flattening for an equator-on view. For each triaxial shape family, both interior arrangements are evaluated with four internal-interface geometries, distinguished by symbol shape: spherical, oblate-reference, half-distorted, and geometrically similar to the exterior. The triaxial points include the 3, 4, and 5~Myr models; some symbols overlap. These discrete configurations are distinct from the intermediate compositional-segregation sequences shown by the oblate hydrostatic curves. The horizontal bar for the Kiss models shows the rotational-phase range; the other horizontal envelopes also reflect the adopted axis uncertainties. Stress annotations give $S_{\rm VM}$ in MPa; all triaxial models use 17.68\,h rotation period. 
{The ``17.68 h oblate'' annotation refers to the prescribed $f=0.097$ geometries evaluated at the longer period, not the hydrostatic reference. The grey vertical band indicates the adopted oblate-shape constraint at $2\sigma$; this constraint does not directly apply to the phase-averaged triaxial projections. The separate right-hand panel shares the $J_2$ scale: the green point and error bar show the median and 16th--84th percentile interval of the pole-constrained solution of \citet{Proudfoot2025Weywot}, while magenta ticks with downward arrows indicate the alternative robust-outlier-fit upper limits, $J_2<0.026$ ($1\sigma$) and $J_2<0.042$ ($2\sigma$). Annotation arrows in the main panel connect labels to the corresponding model configurations.}}
    %The "17.68 h oblate" annotation refers to the prescribed $f=0.097$ geometries evaluated at the longer period, not the hydrostatic reference. Grey bands indicate the adopted oblate-shape constraint at $1\sigma$ and $2\sigma$. Green bands show the 16th--84th percentile interval of the pole-constrained $J_2$ solution of \citet{Proudfoot2025Weywot} and an illustrative interval obtained by doubling its asymmetric errors. The outlined rectangle marks the overlap of the two inner intervals, not a joint confidence region. Magenta dashed and dotted lines indicate the alternative robust-outlier-fit upper limits, $J_2<0.026$ ($1\sigma$) and $J_2<0.042$ ($2\sigma$).
    %The oblate-shape constraint does not directly apply to the phase-averaged triaxial projections.
    \label{fig:J2vsf}
\end{figure*}

The resulting sequences in the $J_2$--$f$ plane are shown as solid and dotted lines for rotation periods of 8.84 and 17.68~h, respectively, in Fig.~\ref{fig:J2vsf}, together with the other configurations discussed below and the observational constraints summarized in
Sect.~\ref{sect:quaoar_observational_constraints}.

The dashed curves in Fig.~\ref{fig:J2vsf} represent prescribed oblate deformation sequences at 8.84~h. Starting from each differentiated hydrostatic reference, we retain the internal-interface shapes and vary the external flattening at fixed total volume,
\begin{equation}
 a=b=R(1-f)^{-1/3},\qquad c=R(1-f)^{2/3}.
\end{equation}
Component masses and densities remain unchanged, but deformation of the outer ice mantle changes the moments of inertia and therefore $J_2$. The internal interfaces are not re-equilibrated along these sequences. The nominal occultation flattening, $f=0.097$, selects
a particular configuration on each track.

At 8.84~h, the differentiated Quaoar-1 hydrostatic references (covering all serpentinization simulation start times and core compositions) have $f\simeq0.070$--0.072 and $J_2\simeq0.020$--0.022, whereas the homogeneous benchmark has $f=0.1022$ and $J_2=0.0414$. The original locally mixed profiles lie close to the homogeneous case, and the intermediate segregation sequences connect them to the fully segregated endpoints. Increasing central concentration improves agreement with the low quadrupole but reduces the equilibrium flattening below the nominal occultation value. Prescribing $f=0.097$ while retaining the internal boundaries of the 8.84-hour hydrostatic references gives $J_2=0.0249-0.0262$ (again, the range spans the three formation times and both differentiated interior arrangements, fully segregated layers and a mixed silicate core). These deformed configurations require nonhydrostatic support, assessed in the following subsection. At 17.68~h, the differentiated hydrostatic references are much rounder, with $f=0.0172$--0.0179 and $J_2=0.0048$--0.0053; the homogeneous values are approximately 0.0250 and 0.0100, respectively. The differentiated values fall below the inner pole-constrained interval of $J_2$, but are not excluded by the robust-fit upper limits alone.

\paragraph{Triaxial configurations} We also consider three prescribed triaxial geometries: the axis ratios $a/b=1.19$ and $b/c=1.16$ of \citet{Kiss2024}, scaled to the Quaoar-1 volume; the larger solution $(a,b,c)=(620.7,546.5,511.5)$~km of \citet{MargotiTriaxial2026}, with mean density approximately $1.66$~g\,cm$^{-3}$ and the Quaoar-2 composition; and the occultation-based shape $(a,b,c)=(583.3,555.3,510.0)$~km used by \citet{ProudfootWeywot2025}, adopted from \citet{Margoti2024}. The triaxial configurations are evaluated at 17.68~h and are not assumed to be fluid equilibrium solutions.

For each prescribed triaxial exterior, we consider both fully segregated rock--serpentine--ice interiors and mixed rock--serpentine cores beneath ice mantles. For each triaxial family, we also test spherical internal interfaces, oblate interfaces taken from the corresponding long-period hydrostatic reference, half-distorted interfaces, and interfaces geometrically similar to the exterior. The half-distorted and similar prescriptions are defined by
\begin{equation}
 (a_i,b_i,c_i)=r_i
 \left[
 \left(\frac{a}{R}\right)^\beta,
 \left(\frac{b}{R}\right)^\beta,
 \left(\frac{c}{R}\right)^\beta
 \right],
 \qquad R=(abc)^{1/3},
\end{equation}
with $\beta=1/2$ and $\beta=1$, respectively; $\beta=0$ recovers spherical interfaces. 
%This prescription conserves each enclosed volume. %The oblate-reference interfaces are a separate construction and are not recomputed as fluid equipotentials beneath the prescribed triaxial exterior.
In Fig.~\ref{fig:J2vsf}, triaxial models are plotted against their rotational-phase-averaged apparent flattening
for an equator-on view. 

For the Kiss et al. geometry, the four interface prescriptions yield $J_2=0.0418$--0.0428, 0.0435--0.0444, 0.0552--0.0563, and 0.0678--0.0704, respectively, spanning both differentiated interior arrangements and all three formation times. Even spherical interfaces place this family close to the robust $2\sigma$ upper limit, with only the lowest values below it; the more distorted interiors exceed that limit.

The Margoti triaxial solution gives substantially smaller quadrupoles: $J_2=0.0265$--0.0268 for spherical interfaces,
0.0280--0.0283 for oblate-reference interfaces,
0.0331--0.0336 for half-distorted interfaces, and 0.0396--0.0406 for similar ellipsoids. These calculations incorporate both its larger volume and lower bulk density, together with the independently calculated Quaoar-2 component inventories. All four nominal configurations remain below the robust $2\sigma$ upper limit, although they lie above the robust $1\sigma$ limit. Only the spherical-interface cases fall within the upper part of the pole-constrained 16th--84th percentile interval.

For the less elongated shape adopted by
\citet{ProudfootWeywot2025}, the corresponding ranges are
$J_2=0.0196$--0.0201, 0.0213--0.0217,
0.0259--0.0264, and 0.0318--0.0330.
The spherical, oblate-reference, and half-distorted interiors therefore lie within the pole-constrained interval, whereas the similar-interface models exceed its upper edge. All remain below the robust $2\sigma$ upper limit.

{The gravitational constraint used here is the quadrupole
coefficient $J_2$ inferred from departures of Weywot's
orbit from Keplerian motion. It measures the degree-two
axisymmetric departure of Quaoar's gravitational field
from spherical symmetry and depends on the internal
mass distribution as well as the external shape.
At the common reference radius of 549~km, the
pole-constrained solution of \citet{Proudfoot2025Weywot}
gives $J_2=0.018^{+0.009}_{-0.008}$, corresponding to
a 16th--84th percentile interval of 0.010--0.027.
Their alternative treatment of astrometric outliers
provides upper limits of $J_2<0.026$ and $J_2<0.042$
at the reported $1\sigma$ and $2\sigma$ levels,
respectively. These are alternative orbital constraints,
rather than independent measurements to be combined.
For a given external shape, concentrating the denser
material towards the centre and adopting rounder
internal interfaces generally reduces the predicted
quadrupole.

The comparison therefore distinguishes between specific
shape--interior combinations, rather than excluding
triaxiality in general. The more elongated Kiss et al.
geometry produces relatively large quadrupoles: even
its spherical-interface models lie near the robust
$2\sigma$ upper limit, while more distorted interfaces
exceed it. All tested nominal Margoti triaxial
configurations lie below that upper limit, but only
those with spherical internal interfaces fall within
the pole-constrained 16th--84th percentile interval.
The less elongated geometry adopted by Proudfoot et al.
is compatible with that interval for a wider range
of internal-interface prescriptions. Thus, the available
orbital information favours some combinations of
external shape and internal mass concentration over
others, without uniquely determining the interior.
Agreement with $J_2$ establishes gravitational
compatibility, not hydrostatic equilibrium or survival
over geological time. These additional questions require
an assessment of mechanical support and material
rheology, considered below.}

%The comparison shows that the gravitational constraint distinguishes between the proposed triaxial geometries rather than excluding triaxiality in general. The nominal Kiss et al. geometry is difficult to reconcile with the low inferred quadrupole, whereas the new Margoti solution remains compatible with the robust $2\sigma$ upper limit and approaches the pole-constrained interval when its internal interfaces are nearly spherical. Compatibility with these gravitational constraints does not establish mechanical equilibrium or long-term stability, which also depend on the stresses and rheology of the constituent materials.

\subsection{Mechanical support of nonhydrostatic figures}

To compare the nonhydrostatic configurations consistently, we calculate a whole-body stress diagnostic %from static tensor-virial balance. We use 
using the volume-averaged stress identity described by
\citet{Holsapple2004}, evaluating its gravitational and rotational
moments for the adopted layered density distributions. The directional average stress components are obtained as: 
\begin{equation}
%\begin{aligned}
\overline{\sigma}_{ii}
  = \frac{1}{V}\bigg[{\int_V \rho x_i g_i\,dV +\omega^2(1-\delta_{iz})\int_V \rho x_i^2\,dV} \bigg] \\
%\end{aligned}
\end{equation}
where the density $\rho$ is location-dependent, $\omega$ is the angular speed, 
and $g_i$ is the self-gravitational acceleration, evaluated by superposition of homogeneous-ellipsoid fields.
{Here, $\delta_{iz}$ is the Kronecker delta, equal to unity for $i=z$ and zero otherwise.}
%Internal tractions cancel in the whole-body integral. 
To describe the general stress level in a specific configuration we use the von Mises equivalent stress: 
\begin{equation}
 S_{\rm VM}=\left[\frac{(\overline\sigma_{xx}-\overline\sigma_{yy})^2+
 (\overline\sigma_{yy}-\overline\sigma_{zz})^2+
 (\overline\sigma_{zz}-\overline\sigma_{xx})^2}{2}\right]^{1/2}
\end{equation}
%This is the von Mises equivalent of the averaged tensor, not an average of local equivalent stresses. By convexity, it is a lower bound on the maximum local equivalent stress, but supplies neither a unique local stress field nor a material yield strength.
This diagnostic is closely related to the mean deviatoric-stress
components calculated for homogeneous asteroid ellipsoids by
\citet{Holsapple2004} and \citet{Vermersch2025}, while our calculations
allow differentiated density distributions.
This is a measure of the integrated deviatoric
support required by the prescribed geometry and rotation. Fig.~\ref{fig:J2vsf} shows the $S_{\rm VM}$ stress values of the nonhydrostatic configurations. 

For the prescribed oblate figure at $f=0.097$, $S_{\rm VM}=0.62$--0.73~MPa at 8.84~h and
3.14--3.16~MPa at 17.68~h. These ranges span the three formation times and both differentiated interior arrangements. The 17.68-hour value is a fixed-geometry comparison: only the centrifugal contribution is changed, while the interface shapes, $f$, and $J_2$ remain unchanged; this is different from the 17.68-hour hydrostatic reference.

%For the prescribed oblate figure at $f=0.097$, $S_{\rm VM}=0.62$--0.73~MPa at 8.84~h and 3.14--3.16~MPa at 17.68~h (the range spans the three formation times and both differentiated interior arrangements, fully segregated layers and a mixed silicate core). 

For the triaxial configurations, we evaluate the stress diagnostic at the adopted long rotation period of 17.68~h. With spherical, oblate-reference, half-distorted, and geometrically similar internal interfaces, respectively, the shape of \citet{Kiss2024} gives $S_{\rm VM}=6.20$--6.59, 6.48--6.85, 9.13--9.46, and 12.04--12.33~MPa.
The newer triaxial solution of \citet{MargotiTriaxial2026}, using the Quaoar-2 composition and its corresponding size and density, gives smaller values of 3.77--3.92, 3.97--4.11, 5.29--5.43, and 6.82--6.95~MPa. The less elongated shape adopted by \citet{ProudfootWeywot2025} gives the lowest triaxial values: 2.20--2.38, 2.51--2.66, 3.45--3.62, and 4.70--4.86~MPa.

Each range spans the three formation times and both fully segregated interiors and mixed silicate cores. Within every shape family, rounder internal interfaces reduce the integrated deviatoric support required. All tested triaxial configurations nevertheless give larger whole-body stress diagnostics than the prescribed oblate figure at $f=0.097$ and 8.84~h. This comparison uses the rotation period associated with each shape interpretation; it therefore reflects differences in both geometry and centrifugal support.

\begin{figure}
    \centering
    \includegraphics[width=1.0\linewidth]{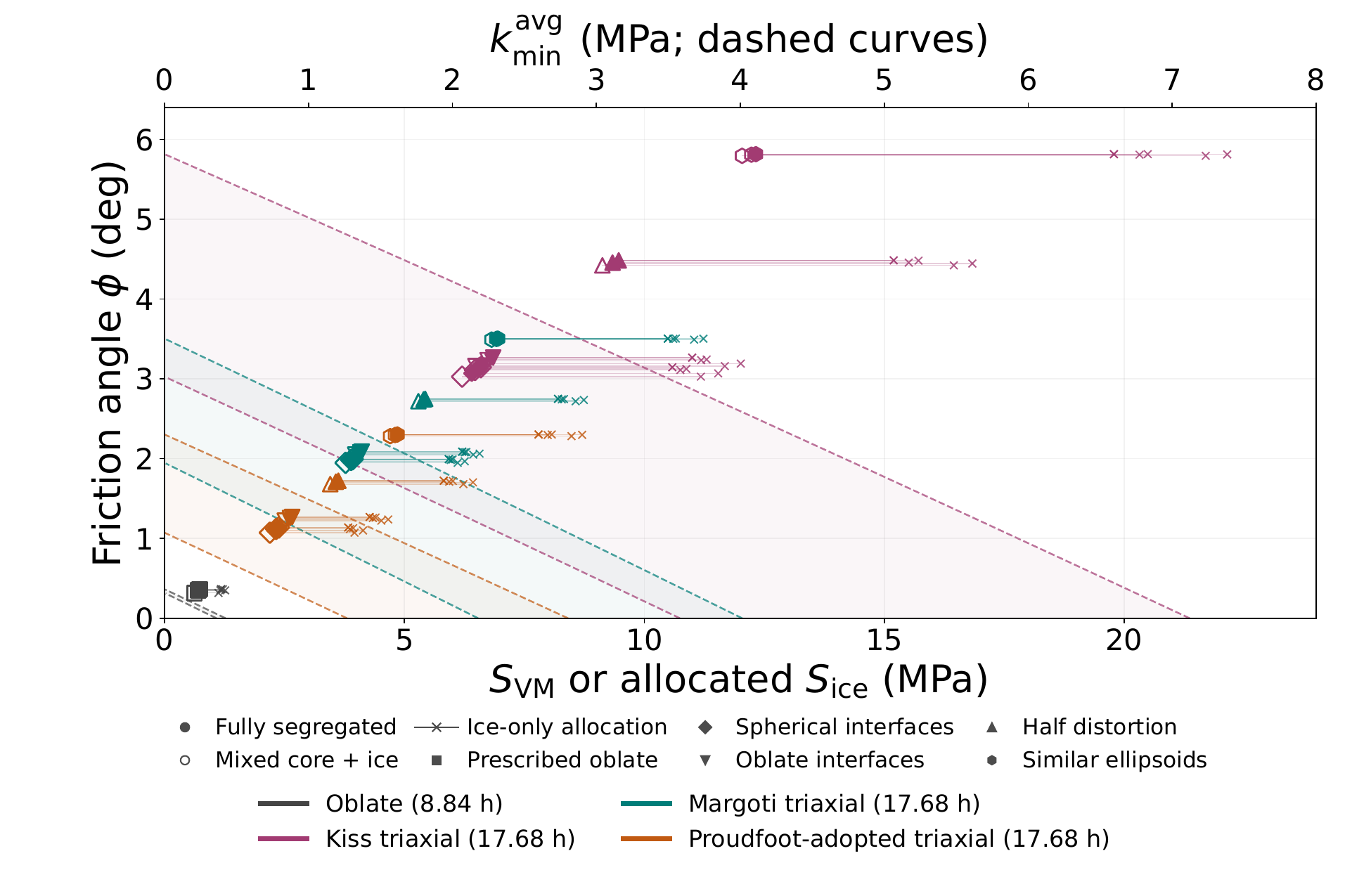}
    \caption{Whole-body stress and frictional-support diagnostics for Quaoar's prescribed figures, adopting 8.84~h for the oblate models and 17.68~h for the triaxial models. Symbols plotted against the lower horizontal axis give the von Mises equivalent of the volume-averaged stress tensor, $S_{\rm VM}$, and the minimum friction angle, $\phi_{\min}^{\rm avg}$, required to satisfy the averaged cohesionless Drucker--Prager criterion. Colours distinguish the external-shape models, symbol shapes identify the internal-interface geometries, and filled/open symbols denote fully segregated interiors/mixed silicate cores beneath ice mantles. The points include simulations beginning 3, 4, and 5~Myr after CAI formation. Crosses connected horizontally to the symbols show the conditional ice-mantle allocation $S_{\rm ice}=S_{\rm VM}(V/V_{\rm ice})$. Their vertical positions retain the whole-body friction thresholds and do not represent an ice-specific failure calculation. Dashed curves, read against the upper horizontal axis, bound the minimum Drucker--Prager intercept $k_{\min}^{\rm avg}(\phi)$ within each shape family; pale shading spans the model range and  describe necessary averaged support requirements.
}
    \label{fig:friction_stress}
\end{figure}

To illustrate a configuration in which the ice mantle carries all volume-integrated deviatoric support, we define
\begin{equation}
 S_{\rm ice}
 \equiv S_{\rm VM}\bigg( \frac{V}{V_{\rm ice}} \bigg)
 %= \frac{S_{\rm V}}{f_{V,\rm ice}},
 \label{eq:ice_stress_allocation}
\end{equation}
where $V$ is the total volume and
$V_{\rm ice}$ is the ice-mantle volume.
This expression follows from assigning a negligible
volume-integrated deviatoric stress to the silicate interior.
It is therefore a conditional mantle-average diagnostic,
not a calculated local stress distribution.
For the oblate models, this allocation gives approximately
$1.1$--$1.3$~MPa, whereas the long-period Kiss triaxial models
require approximately $11$--$22$~MPa.
A spherical core boundary does not itself justify the assumption
of negligible core support. Both the $S_{\rm VM}$ and $S_{\rm ice}$ stress levels are presented in Fig.~\ref{fig:friction_stress} for our configurations.

For comparison, \citet{Vermersch2025} quote representative strengths of approximately 3~MPa for ice and 150, 180, and 220~MPa for granite, basalt, and peridotite, respectively. Our whole-body stress scales are substantially below these intact-rock benchmarks, but several triaxial configurations are comparable to or exceed the quoted ice benchmark. Support confined to an ice mantle would consequently impose more demanding mechanical requirements than support shared with a competent silicate interior. These comparisons are indicative: the quoted strengths are not universal equivalent-stress thresholds, and cannot be transferred directly to fractured, porous, or serpentine-rich material.
%In particular, the strength inferred by \citet{Vermersch2025} from topographic loading is distinct from their averaged deviatoric stresses and from our $S_{\rm VM}$.

A pressure-dependent failure criterion separates these stress requirements from cohesion. Following the Drucker--Prager convention used in small-body strength studies \citep{Holsapple2007}, the averaged necessary stability condition is
\begin{equation}
 \frac{S_{\rm VM}}{\sqrt3}\leq k+3s\overline p,~~
 \overline p=-\frac{\mathrm{tr}\overline{\boldsymbol\sigma}}{3},~~
 s=\frac{2\sin\phi}{\sqrt3(3-\sin\phi)}.
\end{equation}

Here $k$ is the Drucker--Prager cohesion parameter, defining the yield threshold at zero mean pressure; $s$ is the dimensionless friction parameter; $\phi$ the friction angle; and $\overline p$ is the mean pressure from compression. 

%Here $k$ is the Drucker--Prager intercept and $\phi$ the friction angle. Mean pressures are approximately 56--59~MPa. 
For our Quaoar configurations, the cohesionless (k\,=\,0) thresholds range from friction angles of $\phi\simeq0.32$--$0.36^\circ$ for the 8.84-hour oblate cases to $5.79$--$5.82^\circ$ for the most demanding triaxial cases at 17.68~h (Fig.~\ref{fig:friction_stress}); all adopted triaxial configurations pass below approximately $\phi\lesssim6^\circ$. A comparison may be provided by \citet{Vermersch2025}, who similarly determine the minimum friction angles
required to support the observed shapes of large main-belt asteroids at their present rotation rates. They obtain angles generally below $1^\circ$ for objects compatible with Maclaurin figures, values up to approximately $5^\circ$ for their volatile-rich sample, and $2^\circ$--$14^\circ$ for most objects incompatible with hydrostatic equilibrium.
Our Quaoar thresholds lie within this range, indicating that the required averaged frictional resistance is similar in the context of nonhydrostatic small-body figures. However, their homogeneous ellipsoidal models and our differentiated interiors have different stress distributions.

To assess how frictional resistance reduces the cohesion required to support the prescribed figures, we also calculate the minimum required cohesion: 
\begin{equation}
 k_{\min}^{\rm avg}(\phi)
 =\max\left[
 0,\,
 \frac{S_{\rm VM}}{\sqrt{3}}
 -3s(\phi)\,\overline{p}
 \right]
 \label{eq:kmin_avg}
\end{equation}

\noindent $k_{\min}^{\rm avg}(\phi)$ are shown as dashed curves, read against the top horizontal axis in Fig.~\ref{fig:friction_stress}. 
At a given friction angle on the vertical axis, these curves show the minimum
Drucker--Prager cohesion parameter required across each model family. Their intersections with $k=0$ identify the friction angles above which no cohesion is required by the volume-averaged criterion. This illustrates that MPa-level deviatoric stresses do not necessarily imply
comparable cohesion as confining pressure contributes to frictional resistance. 

%Passing the averaged failure criterion does not establish that a figure can persist for 4.5~Gyr. Local stress concentrations, low-pressure near-surface regions, and interface tractions may impose stronger requirements, while temperature-dependent creep can relax a figure without brittle failure.
%The results therefore favour the oblate and rounder-interior configurations in terms of their smaller integrated support requirements, but do not by themselves establish the geological longevity of any prescribed figure

Our stress analysis therefore identifies a hierarchy of mechanical support requirements rather than a unique admissible figure. The 8.84~h oblate configurations require the least
integrated deviatoric support, while rounder internal interfaces
reduce the stress requirements within each triaxial family.
Nevertheless, all tested configurations satisfy the
volume-averaged cohesionless Drucker--Prager criterion at
friction angles below approximately $6^\circ$, indicating that
their MPa-level stress diagnostics do not necessarily require
comparable material cohesion. Support confined to the ice
mantle is more demanding than support distributed throughout
the interior, particularly for the most elongated figures. Thus, the averaged analysis does not exclude the prescribed triaxial shapes on strength grounds, but neither establishes their local mechanical stability nor their preservation over
4.5~Gyr; the latter depends on the distribution of stress and
temperature-dependent creep, considered below.

\subsection{Ice creep and the preservation of non-hydrostatic figures}
\label{sec:ice_creep}

To assess the sensitivity of ice deformation to temperature,
stress, and grain size, we calculated characteristic
strain-accumulation times for differential stresses of
$\sigma=1$, 2, and 3~MPa over $T=100$--240~K.
These stresses represent illustrative local loading conditions for the low S$_{\rm VM}$ configurations among the shapes and rotation periods investigated;
they are not identified directly with the whole-body averaged
stress diagnostic or its conditional allocation to the ice mantle.
We adopted the composite flow law of \citet{Goldsby2001} to obtain the creep strain rate:
\begin{equation}
 \dot{\epsilon}_{\rm G}
 =
 \dot{\epsilon}_{\rm diff}
 +\left(
 \dot{\epsilon}_{\rm basal}^{-1}
 +\dot{\epsilon}_{\rm GBS}^{-1}
 \right)^{-1}
 +\dot{\epsilon}_{\rm disl},
\end{equation}
where diffusion and dislocation creep act in parallel with
coupled basal slip and grain-boundary sliding. We considered 
grain sizes of $d=0.1$, 1, and 10~mm; smaller grains enhance the grain-size-sensitive contributions, whereas the dislocation-creep contribution is independent of $d$. We use the low-temperature coefficients tabulated by \citet{Goldsby2001LPI}. 
%; the complete parameter set and unit conventions are provided in Appendix~\ref{app:ice_creep}.

\begin{figure}
    \centering
    \includegraphics[width=0.99\linewidth]{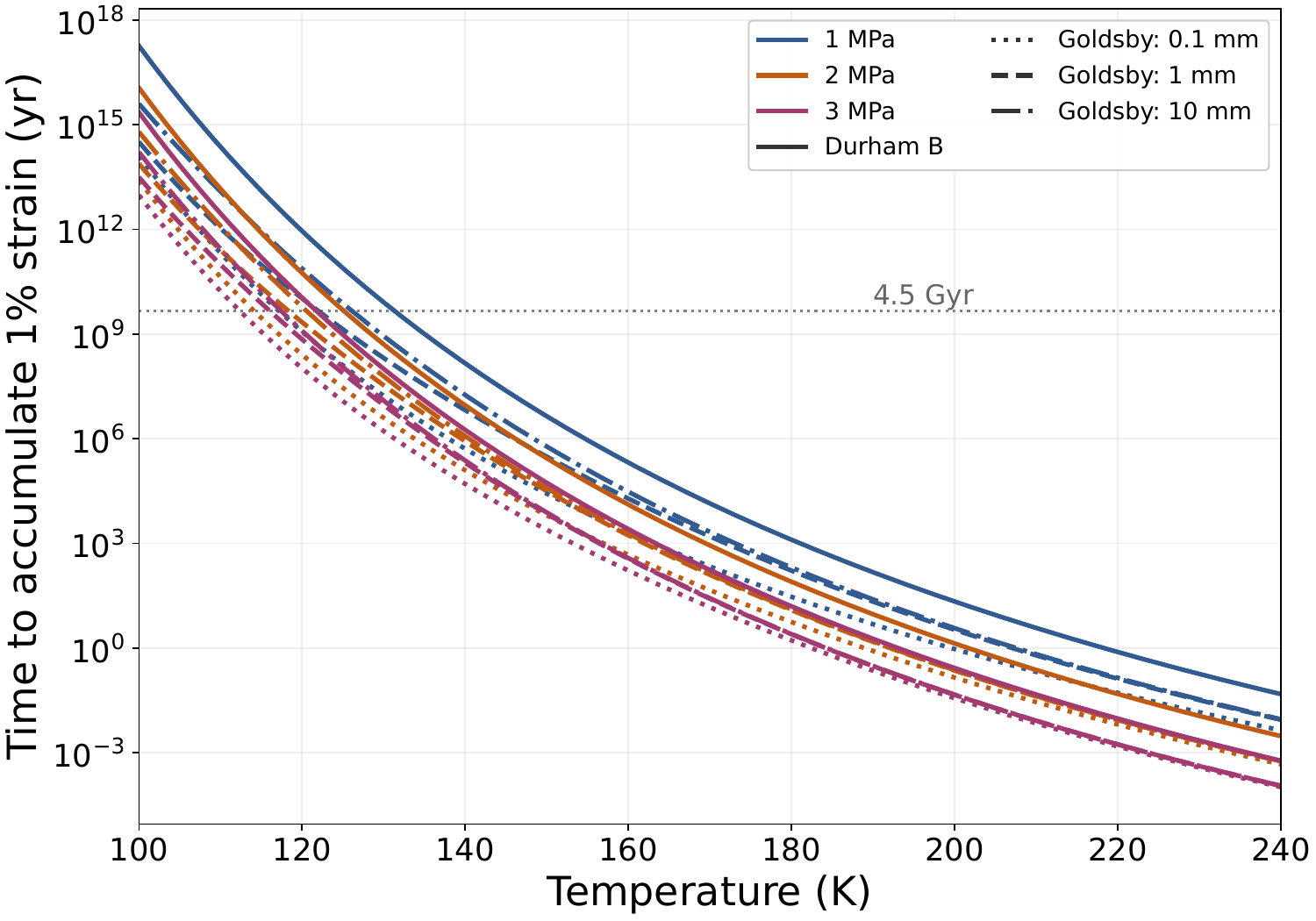}
   \caption{
Time required to accumulate 1\% creep strain in water ice
as a function of temperature, assuming constant differential
stresses of 1, 2, and 3~MPa (colours).
Dotted, dashed, and dash-dotted curves show the Goldsby composite
flow law for grain sizes of 0.1, 1, and 10~mm, respectively.
Solid curves show the independently calibrated dislocation-creep
regime~B tabulated by \citet{DurhamStern2001}, which is
grain-size independent ($p=0$).
The horizontal line marks 4.5~Gyr.
Pressure corrections are neglected in both prescriptions.
The low-temperature predictions involve substantial extrapolation
of laboratory flow laws; the Durham curves retain regime~B
throughout and do not include a transition to regime~C.
These constant-condition strain-accumulation times are not
global figure-relaxation times.
}
    \label{fig:creep}
\end{figure}

As an independent comparison, we also evaluated strains using 
the dislocation-creep regime~B applying Equation~10 and
Table~1 in \citet{DurhamStern2001}. For this dislocation-creep branch the grain-size exponent is $p=0$, i.e. the creep strain does not depend on grain size: 
\begin{equation}
 \dot{\epsilon}_{\rm D}
 =
 10^{5.1}
 \left(\frac{\sigma}{1~{\rm MPa}}\right)^4
 \exp\left(-\frac{61\,000~{\rm J\,mol^{-1}}}{RT}\right)
 ~{\rm s^{-1}}
\end{equation}
%where $R$ is the gas constant. 
This latter calculation provides an independent
dislocation-creep calibration, rather than a complete alternative
composite rheology; in particular, its continuation to low
temperature does not include a transition to regime~C.
Pressure corrections are omitted in both calculations. 
For each prescription we calculate \( t_{1\%} \), i.e. the time to 1\% creep strain assuming constant stress, temperature, and grain size.
The results are presented in Fig.~\ref{fig:creep}.

Both prescriptions predict a strong decrease in deformation
time with increasing temperature, providing very short \( t_{1\%} \) timescale at high, T\,$\gtrsim$\,200\,K temperatures. 
%For example, the Durham calculation gives $t_{1\%}\simeq2.1\times10^5$~yr at 160~K and 1~MPa, decreasing to approximately 21~yr at 200~K.
%At 3~MPa, the corresponding times are approximately
%$2.5\times10^3$~yr and 0.27~yr.
The Goldsby composite predicts faster deformation under the
tested conditions, with the largest grain-size effects wheregrain-size-sensitive creep contributes substantially.
The curves approach one another as dislocation creep becomes dominant.

Formally, the Durham law gives $t_{1\%}$\,=\,4.5\,Gyr at $\sim$130--120~K for 1-3\,MPa, while the Goldsby composite gives corresponding temperatures of
approximately 115~K for 0.1-mm grains; 120~K for 1-mm grains; and 122\,K for 10-mm grains. 
These values illustrate sensitivity to the adopted rheology
and microstructure, but should not be interpreted as precise temperature limits for preservation: they require substantial extrapolation to low temperatures and geological strain rates.

The calculations indicate that warm ice subject to sustained MPa-level differential stresses can deform readily, whereas sufficiently cold ice may accumulate little strain over the age of the Solar System. Preservation of a nonhydrostatic figure therefore depends on where the supporting stresses occur within the temperature profile. A global relaxation calculation must additionally account for stress redistribution, the reduction of stress as deformation proceeds, and the mechanical coupling between the ice mantle and silicate interior.

%Preservation for 4.5~Gyr additionally requires sufficiently slow creep. A representative constitutive form is \mbox{$\dot\epsilon_{\rm eq}=A_0d^{-m}\sigma_{\rm eq}^{n}\exp[-Q/(\mathcal RT)]$}, where the coefficients and active deformation mechanism depend on grain size, temperature, and material \citep{GoldsbyKohlstedt2001}. The relevant constraint is the accumulated local strain $\int\dot\epsilon_{\rm eq}\,dt$, evaluated along the thermal and stress histories; the nonlinear creep law cannot be evaluated reliably by substituting the whole-body averaged diagnostic for the local stress. As an illustrative screening scale only, limiting accumulated equivalent strain to 0.03 over 4.5~Gyr requires a time-averaged rate below $2.1\times10^{-19}$~s$^{-1}$. This tolerance is not a calculated relation between strain and figure change. A cold outer shell could retain a fossil figure while warmer regions relax, but this requires a coupled thermal and mechanical calculation, including redistribution of load. Moreover, the survival interval begins when the figure was established or frozen in, and need not equal the Solar System age. Our results identify configurations compatible with necessary static constraints; they do not establish 4.5-Gyr preservation. A fossil figure could record changes in rotation or differentiation followed by incomplete relaxation, and is not uniquely evidence for tidal despinning by Weywot.

%%%%%%%%%%%%%%%%%%%%%%%%%%%%%%%%%%%%%%%%%%%%
\section{Fossil figures and the limits of tidal despinning}
\label{sec:oblate_fossil}

\subsection{A fossil figure despinned by Weywot}

Fossil rotational figures have been proposed for large
main-belt asteroids. In particular, \citet{Vermersch2025} found
that the present figure of (48)~Doris could be compatible with
a homogeneous Maclaurin spheroid at a rotation period of
approximately 6.1~h, compared with its current 11.9~h period,
and identified several additional fossil-shape candidates.

We tested this interpretation for Quaoar for the
nominal occultation flattening $f=(a-c)/a=0.097$ of the oblate solution by \citet{Margoti2026},
adopting a present rotation period of 8.84~h, a volume-equivalent radius
of 547.2~km, and a bulk density of $1750$~kg\,m$^{-3}$. For each
serpentinization-derived interior, we adjusted the rotation period until
the nested-spheroid equilibrium approximation reproduced the prescribed
flattening, allowing the internal boundaries to adjust while conserving
component masses and volumes.

The fully segregated rock--serpentine--ice models reach $f=0.097$ at
periods of 7.535, 7.508, and 7.511~h for simulations beginning 3, 4,
and 5~Myr after CAI formation, respectively. The corresponding
mixed-silicate-core models require 7.662, 7.557, and 7.511~h. Thus, the differentiated interiors would require a subsequent period increase of approximately 71--80~min to reach 8.84~h. In contrast, the original locally mixed profiles require approximately 9.01--9.02~h rotation periods, and the homogeneous model requires 9.065~h. These latter configurations
do not require an earlier faster rotation to explain the nominal
flattening. 
%These results use the central observed flattening and do not propagate its uncertainty.

We evaluated whether Weywot could have absorbed the required spin angular momentum through outward tidal migration. For a circular, prograde orbit, constant masses, and a frozen internal geometry, the angular momentum change is 
\begin{equation}
  \Delta L = C\,2\pi\left(\frac{1}{P_i}-\frac{1}{P_f}\right)
 =
 m_{\rm W}\sqrt{GM}
 \left(\sqrt{a_f}-\sqrt{a_i}\right)
 \label{eq:fossil_angular_momentum}
\end{equation}
where $C$ is Quaoar's polar moment of inertia, $M$ and $m_{\rm W}$ are
the primary and satellite masses, and $P_i$ and $P_f$ are the initial and final rotation periods.
We adopt a final semi-major axis of $a_f=13329$~km \citep{Proudfoot2025Weywot}. An upper
bound on the available transfer follows by placing the initial orbit
just outside corotation,
\begin{equation}
 a_i = 
 a_{\rm co}(P_i)=
 \left(\frac{GM P_i^2}{4\pi^2}\right)^{1/3}.
 \label{eq:aco}
\end{equation}
This is a limiting angular-momentum budget rather than a finite-time migration solution: the tidal torque vanishes at exact corotation. From this, the maximum possible slowdown is: 
\begin{equation}
\Delta P_{\max}
=
P_i\left[
\left(
1-\frac{P_i m_{\rm W}\sqrt{GM}}{2\pi C}
\left[
\sqrt{a_f}
-\left(\frac{GM P_i^2}{4\pi^2}\right)^{1/6}
\right]
\right)^{-1}-1
\right].
\end{equation}

For the differentiated fossil figures, slowing to 8.84~h requires
$\Delta L_{\rm spin}=(3.61$--$4.01)\times10^{27}$
kg\,m$^2$\,s$^{-1}$. Using satellite masses of
$1.1\times10^{18}$ \citep{Collyer2026} and $1.4\times10^{18}$~kg \citep{MargotiTriaxial2026}, the maximum orbital
angular-momentum gains are only approximately
$0.80\times10^{27}$ and $1.02\times10^{27}$
kg\,m$^2$\,s$^{-1}$, respectively. These transfers increase the initial
7.51--7.66~h periods by approximately 14 and 18~min, leaving final
periods of approximately 7.74--7.96~h. Weywot therefore supplies only
about 20--28\% of the required transfer in this scenario. Increasing
tidal dissipation changes the migration rate but cannot remove this
angular-momentum shortfall.

\medskip
We also explored whether less centrally concentrated interiors could reconcile the nominal flattening with the restricted spin evolution, following the mixing described in Sect.~\ref{sect:j2vsf} (Eqs.~\ref{eq:x1} and \ref{eq:x2}).
Along our prescribed interpolation between the original mixed profiles ($z=0$) and complete segregation ($z=1$), the maximum-migration solutions occur at $z=0.266$--0.273 for $m_{\rm W}=1.1\times10^{18}$~kg and $z=0.310$--0.317 for
$m_{\rm W}=1.4\times10^{18}$~kg. Their initial equilibrium periods are approximately 8.600 and 8.533~h, respectively. Note that the internal geometry of these fossil-figure models differs from that used for the prescribed oblate deformation tracks in Sect.~\ref{sect:j2vsf}. Those tracks retain the internal interfaces of the 8.84-hour hydrostatic reference while varying the external flattening. Here, both the external and internal interfaces adjust to the earlier equilibrium rotation, and the resulting geometry is assumed to remain fixed during subsequent despinning. Consequently, the stress values reported for the prescribed oblate tracks cannot be assigned directly to these fossil configurations.

%The parameter $s$ describes the interpolation of compositional distributions; it is not the fraction of the body's mass that has differentiated. These configurations retain substantial rock--serpentine--ice mixing and represent the greatest central concentration compatible with the assumed maximum transfer along this model sequence.

This reconciliation introduces a gravitational trade-off. The partially segregated fossil figures predict $J_2\simeq0.0359$--0.0364 at a reference radius of 549~km. These values lie below the robust $2\sigma$ upper limit of 0.042, but above the robust $1\sigma$ upper limit of 0.026 and the pole-constrained 16th--84th percentile interval \citep{Proudfoot2025Weywot}. Stronger differentiation improves agreement with the low quadrupole but requires more despinning than nominal-mass Weywot migration can supply.

Our angular-momentum constraints are consistent with the tidal-evolution calculations by \citet{Regaly2025}, who found that Weywot cannot substantially slow Quaoar's rotation even with an adopted satellite mass of $4.19\times10^{18}$~kg, approximately three to four times larger than the recent estimates used here.

An oblate fossil figure is a conditional interpretation, not a demonstrated evolutionary history. A strongly differentiated version requires another angular-momentum sink or evolution of the moment of inertia.
%, in which case the spin contribution must be evaluated as $C_i\omega_i-C_f\omega_f$. 
A mostly mixed, partially segregated version can satisfy the angular-momentum budget, but agrees only with the broader gravitational constraint. Furthermore, our budget calculation assumes preservation of the external and internal geometry; it does not demonstrate resistance to failure or creep over geological time. Establishing such preservation requires a separate thermal and mechanical evolution
calculation.

\subsection{Despinning by an inner satellite}
\label{sec:inner_satellite_spin}

An undetected satellite interior to Weywot could absorb angular momentum from Quaoar through outward tidal migration. However, a surviving satellite would also contribute to the gravitational quadrupole inferred from Weywot's orbit. \citet{Proudfoot2025Weywot} discuss this possibility as an explanation for the large apparent $J_2$ obtained in their
unconstrained-pole orbital solution. Here we instead ask how much despinning an inner satellite could produce while remaining compatible with their low-$J_2$ constraints.

For a satellite of mass $m_s\ll M$ on a circular equatorial orbit of
semimajor axis $a_f$, its orbit-averaged contribution is equivalent,
to quadrupole order, to that of an equatorial ring:
\begin{equation}
 \Delta J_2 \simeq
 \frac{1}{2}\frac{m_s}{M}
 \left(\frac{a_f}{R_{\rm ref}}\right)^2,
 \label{eq:satellite_quadrupole}
\end{equation}
where $M$ is Quaoar's mass and $R_{\rm ref}=549$~km
\citep[their Equation~4]{Proudfoot2025Weywot}.
%This is an additional effective quadrupole, rather than a change in Quaoar's intrinsic gravitational coefficient. 
In this approximation,
\begin{equation}
 J_{2,\rm effective}\simeq J_{2,\rm body}+\Delta J_2,
 \qquad
 \Delta J_2\leq J_{2,\lim}-J_{2,\rm body}.
 \label{eq:satellite_quadrupole_budget}
\end{equation}
A positive satellite contribution cannot reconcile an
intrinsic body quadrupole that already exceeds the adopted upper limit.

Assuming prograde outward migration from $a_i$ to $a_f$, constant
masses, a fixed polar moment of inertia $C$, negligible satellite spin,
and no external angular-momentum exchange, conservation gives
\begin{equation}
 C\,2\pi\left(\frac{1}{P_i}-\frac{1}{P_f}\right)
 =
 m_s\sqrt{GM}\left(\sqrt{a_f}-\sqrt{a_i}\right).
 \label{eq:inner_satellite_angular_momentum}
\end{equation}
%The following bounds are derived by combining this angular-momentum
%balance with Equation~\ref{eq:satellite_quadrupole}; they are not
%despinning results reported by \citet{Proudfoot2025Weywot}.
Eliminating the satellite mass gives
\begin{equation}
 \Delta L =
 2MR_{\rm ref}^{2}\sqrt{GM}\,\Delta J_2\,a_f^{-3/2}
 \left(1-\sqrt{\frac{a_i}{a_f}}\right).
\end{equation}
Defining $\lambda=C/(MR_{\rm ref}^{2})$, the period increase is
\begin{equation}
 \Delta P=P_f-P_i=P_i\frac{\eta}{1-\eta},
 \
 \eta=
 \frac{P_i\sqrt{GM}}{\pi\lambda}a_f^{-3/2}
 \Delta J_2
 \left(1-\sqrt{\frac{a_i}{a_f}}\right)
 \label{eq:dj2_period_increase}
\end{equation}
for $0\leq\eta<1$. %All periods in these expressions are in seconds.
A generous upper bound follows by allowing migration to begin just
outside the initial corotation radius (see Eq.~\ref{eq:aco}).
%\begin{equation}
% a_i\rightarrow a_{\rm co}(P_i)^+,
% \qquad
% a_{\rm co}(P_i)=
% \left(\frac{GM P_i^2}{4\pi^2}\right)^{1/3}.
%\end{equation}
With $x=a_f/a_{\rm co}>1$, Eq.~\ref{eq:dj2_period_increase} becomes
\begin{equation}
 \eta(x)=
 \frac{2\Delta J_2}{\lambda}
 x^{-3/2}\left(1-x^{-1/2}\right).
\end{equation}
At fixed allowed $\Delta J_2$, maximizing this expression over the
final orbital radius gives $x=16/9$ and hence
\begin{equation}
 \frac{\Delta P}{P_i}
 \leq
 \frac{27\Delta J_2}{128\lambda-27\Delta J_2}.
 \label{eq:maximum_slowdown_quadrupole}
\end{equation}
%For a small fractional slowdown,
%\begin{equation}
% \frac{\Delta P}{P_i}
% \lesssim \frac{27}{128\lambda}\Delta J_2.
%\end{equation}
The optimal radius is a mathematical upper-bound configuration,
not a demonstrated stable or physically accessible satellite orbit.

For illustration, adopting $\lambda=0.32$ (a centrally concentrated distribution) and $P_i=8$~h, an allowed
satellite contribution of $\Delta J_2=0.006$ permits a period increase
of at most approximately 1.9~min. Even an allowance of
$\Delta J_2=0.022$ permits only approximately 7.1~min.
The available allowance depends on the interior and figure of Quaoar:
configurations with larger intrinsic $J_2$ leave less room for a
satellite under the robust limits of 0.026 and 0.042 reported by
\citet{Proudfoot2025Weywot}. Consequently, the additional quadrupole
and the angular-momentum capacity of a surviving inner satellite
cannot be considered independently.

These limits are angular-momentum bounds, not tidal-evolution
timescales or demonstrations of orbital stability. Beginning exactly
at corotation produces no tidal torque, and Roche-region constraints,
interactions with the rings, and incomplete migration can further
reduce the available transfer. Moreover, the orbit-averaged
quadrupole approximation requires sufficient separation from
Weywot and does not capture resonant or time-dependent perturbations.
Inclined or eccentric satellites require a more general dynamical
treatment. The bounds also assume that the migrating satellite
survives at its present orbit; a lost satellite or an evolving
moment of inertia requires a separate angular-momentum history.

\subsection{Fossil triaxial figure}

The slowly rotating triaxial solutions may represent an inherited nonhydrostatic figure, but it cannot presently be identified with any unchanged equilibrium figure established at a faster rotation rate.

None of the triaxial figures considered here is compatible with a classical homogeneous Jacobi ellipsoid: their polar-to-equatorial axis ratios, $c/a$, are substantially larger than those required by the Jacobi sequence at the corresponding equatorial elongations, $b/a$. Matching $b/a$ alone requires rotation periods of approximately 4.74\,h, 4.85\,h, and 4.71\,h for the Kiss, Margoti (2026), and Proudfoot-adopted shapes, respectively, at their adopted bulk densities. These equilibrium figures would have $c/a\simeq0.53$--0.57, compared with approximately 0.72--0.87 for the inferred shapes. Thus, even substantially faster rotation cannot reproduce both axis ratios simultaneously, and an earlier Jacobi configuration could only be an ancestor of the present figure if substantial subsequent shape evolution occurred.

Internal differentiation modifies the sequence of triaxial equilibrium figures, but its effect appears insufficient to explain Quaoar's inferred shapes. \citet{StaelenHure2026} found that the axisymmetric--triaxial bifurcation in two-layer models occurs at $c/a\lesssim0.604$ over the parameter range explored, well below $c/a\simeq0.724$ for the \citet{Kiss2024} solution. The Margoti (2026)
and Proudfoot-adopted figures have still larger ratios,
$c/a\simeq0.824$ and $0.874$, respectively. Thus, the available differentiated equilibrium models reinforce the interpretation that these triaxial figures require nonhydrostatic support.

A possible history of a triaxial figure may involve impact- or merger-generated deformation, followed by partial gravitational relaxation and cooling that arrested the evolution before axisymmetry was reached. Alternatively, despinning and structural evolution could have modified an earlier rotational figure before its remaining deformation became mechanically supported. These interpretations require neither the present external geometry nor its internal interfaces to have been hydrostatic at any single earlier epoch. Our stress diagnostics quantify a necessary integrated support requirement for the prescribed configurations, but do not demonstrate their formation or long-term preservation. In particular, a history involving substantial despinning requires an angular-momentum budget beyond that supplied by nominal-mass Weywot migration alone.

%%%%%%%%%%%%%%%%%%%%%%%%%%%%%%%%%%%%%%%%%%%
\section{Conclusions}

Quaoar is emerging as one of the best-constrained examples among dwarf-planet candidates for testing departures from hydrostatic equilibrium. Its combination of occultation-derived shapes, rotational light curves, and satellite-based gravitational constraints allows the external figure and internal mass distribution to be examined together. Our calculations show that their interpretation depends on both the degree of differentiation and the geometry of internal
interfaces. A figure consistent with the observed shape and gravitational quadrupole need not be hydrostatic, and its mechanical admissibility does not by itself establish preservation over the age of the Solar System.

The possible nonhydrostatic character of Quaoar also
complicates a simple fossil-figure interpretation. Its present shape cannot necessarily be attributed to an earlier equilibrium configuration followed only by tidal despinning: the angular-momentum budget and the ability of its interior to preserve deformation impose additional constraints. Quaoar's figure may instead record a combination of differentiation, cooling, collisional deformation, and incomplete relaxation. Mineral hydration may contribute to this history by modifying the composition and water inventory from which the subsequent interior develops.

Tentative asymmetries in the rotational light curves of Makemake \citep{Kiss2024makemake} and Gonggong \citep{Pal2016} motivate similar investigations. However, the available photometry does not unambiguously distinguish between single- and double-peaked light curves, leaving both surface albedo variations and shape-induced modulation as possible explanations. Their available shape constraints are not yet sufficient for an assessment comparable to that possible for Quaoar. Nevertheless, precise astrometry of their satellites may constrain the gravitational quadrupole $J_2$, through either a detection of non-Keplerian orbital motion or an upper limit on its magnitude. Combined with improved shape and spin-pole measurements, these constraints could help distinguish between alternative interior configurations and test their compatibility with hydrostatic equilibrium. Establishing nonhydrostatic figures in these objects would strengthen the view that the shapes of large TNOs can preserve information about their early evolution, beyond that provided by their present rotation and bulk density.

Further occultations sampling different rotational phases, improved spin-pole and satellite-orbit constraints, and coupled thermal--mechanical models are needed to distinguish between the competing interpretations. 

{Resolving the ambiguity between Quaoar's 8.84 and 17.68~h rotation periods is a particularly important observational priority. Densely sampled, multi-band photometry spanning several candidate 17.68-hour rotations could establish whether successive 8.84-hour cycles exhibit reproducible differences. Establishing the true rotation period would strongly discriminate between the proposed shape interpretations: the oblate model is associated with an 8.84~h rotation, whereas the triaxial models adopt $\sim$17.68~h.
Resolving this ambiguity would therefore directly test the currently proposed configurations and substantially narrow the range of interior and mechanical-support
models considered here. }

{Overall, Quaoar provides a test of how early chemical alteration and subsequent redistribution of rock and ice may remain recorded in a body's present shape and gravitational field. Connecting these observables to interior evolution offers a way to investigate the histories of distant icy bodies whose interiors cannot be observed directly.}

%%%%%%%%%%%%%%%%%%%%%%%%%%%%%%%%%%%%%%%%%%%%%%%%%%%%%%%%%%%%%%%%%%%%%%

\begin{acknowledgments}
We thank the support of Konkoly Observatory through the Public Service Financing Contract (KFSZ) with the HUN-REN Hungarian Research Network. We thank our reviewer for the useful comments that helped to improve the manuscript.
\end{acknowledgments}

%\vspace{5mm}

%\facility{IRTF(SpeX-GuideDog)}

%\software{astropy \citep{astropy:2013, astropy:2018, astropy:2022}
%        Photutils \citep{photutils2023}
%          }
%\clearpage 

\bibliography{tno}{}
\bibliographystyle{aasjournalv7}

%\appendix

%\input{creep}

\end{document}